\documentclass[fleqn,usenatbib]{mnras}

\usepackage{newtxtext,newtxmath}

\usepackage[T1]{fontenc}

\DeclareRobustCommand{\VAN}[3]{#2}
\let\VANthebibliography\thebibliography
\def\thebibliography{\DeclareRobustCommand{\VAN}[3]{##3}\VANthebibliography}

\usepackage{graphicx}	
\usepackage{amsmath}	
\usepackage{xcolor}	
\usepackage{booktabs}	

\newcommand{\Gaia}{\textit{Gaia} }
\newcommand{\lv}{l_{\mathrm{v}}}

\title[Two types of spiral arm with Gaia DR4]{The vertex deviation of young giants with \Gaia DR4: Two types of spiral arm in the Milky Way disc?}

\author[N. Funakoshi et al.]{
Natsuki Funakoshi,$^{1,2}$\thanks{E-mail: \href{mailto:natsuki.funakoshi@fysik.lu.se}{natsuki.funakoshi@fysik.lu.se}}
Daisuke Kawata,$^{2,3}$ 
Brian Thorsbro,$^{1,4}$
George M. Seabroke,$^{2}$
Aisha S. Almannaei,$^{2}$
\newauthor
Robert J.~J. Grand,$^{5}$
Jason A.~S. Hunt,$^{6}$
\\
$^{1}$Division of Astrophysics, Department of Physics, Lund University, Box 118, 221 00 Lund, Sweden\\
$^{2}$Space and Climate Physics, Mullard Space Science Laboratory, University College London Holmbury St. Mary, Dorking, Surrey, RH5 6NT, UK\\
$^{3}$National Astronomical Observatory of Japan, 2-21-1 Osawa, Mitaka, Tokyo 181-8588, Japan\\
$^{4}$Université Côte d’Azur, Observatoire de la Côte d’Azur, CNRS, Laboratoire Lagrange, 06000 Nice, France\\
$^{5}$Astrophysics Research Institute, Liverpool John Moores University, 146 Brownlow Hill, Liverpool L3 5RF, UK\\
$^{6}$School of Mathematics \& Physics, University of Surrey, Stag Hill, Guildford GU2 7XH, UK
}

\date{Accepted XXX. Received YYY; in original form ZZZ}

\pubyear{\the\year{}}

\begin{document}
\label{firstpage}
\pagerange{\pageref{firstpage}--\pageref{lastpage}}
\maketitle

\begin{abstract}
The nature of the spiral arms of the Milky Way is still under debate. The vertex deviation, $\lv$, measures the tilt of the velocity ellipse in the radial--azimuthal velocity plane and provides a critical test of spiral-arm models. Classical density-wave theory predicts that $\lv$ changes sign both near arm density maxima and in inter-arm regions. In simulations with dynamic/transient spiral arms, this pattern of sign changes is not always seen, and $\lv$ near arm density maxima can be positive, negative, or close to zero. Using 12\,899 young giants with \textit{Gaia} DR4, we map $\lv$ in the Milky Way disc with a hierarchical Bayesian forward model, and compare the map with the over-density of young giants and with the spiral arms traced by high-mass star-forming regions. We find that the relation between $\lv$ and the spiral structure differs with Galactocentric radius. In the outer disc, at $R \gtrsim 10$~kpc, $\lv$ does not show the behaviour expected for density waves: it is positive at the Perseus arm and negative at the Outer arm. This is consistent with dynamic/transient spiral arm picture. In contrast, in the inner disc, at $R \approx 7$--9.5~kpc, $\lv$ appears to change sign as expected for density waves. These results suggest that density-wave-like and dynamic-arm-like behaviour coexist in the Milky Way disc depending on radius.
\end{abstract}




\begin{figure}
  \centering
  \includegraphics[width=\columnwidth]{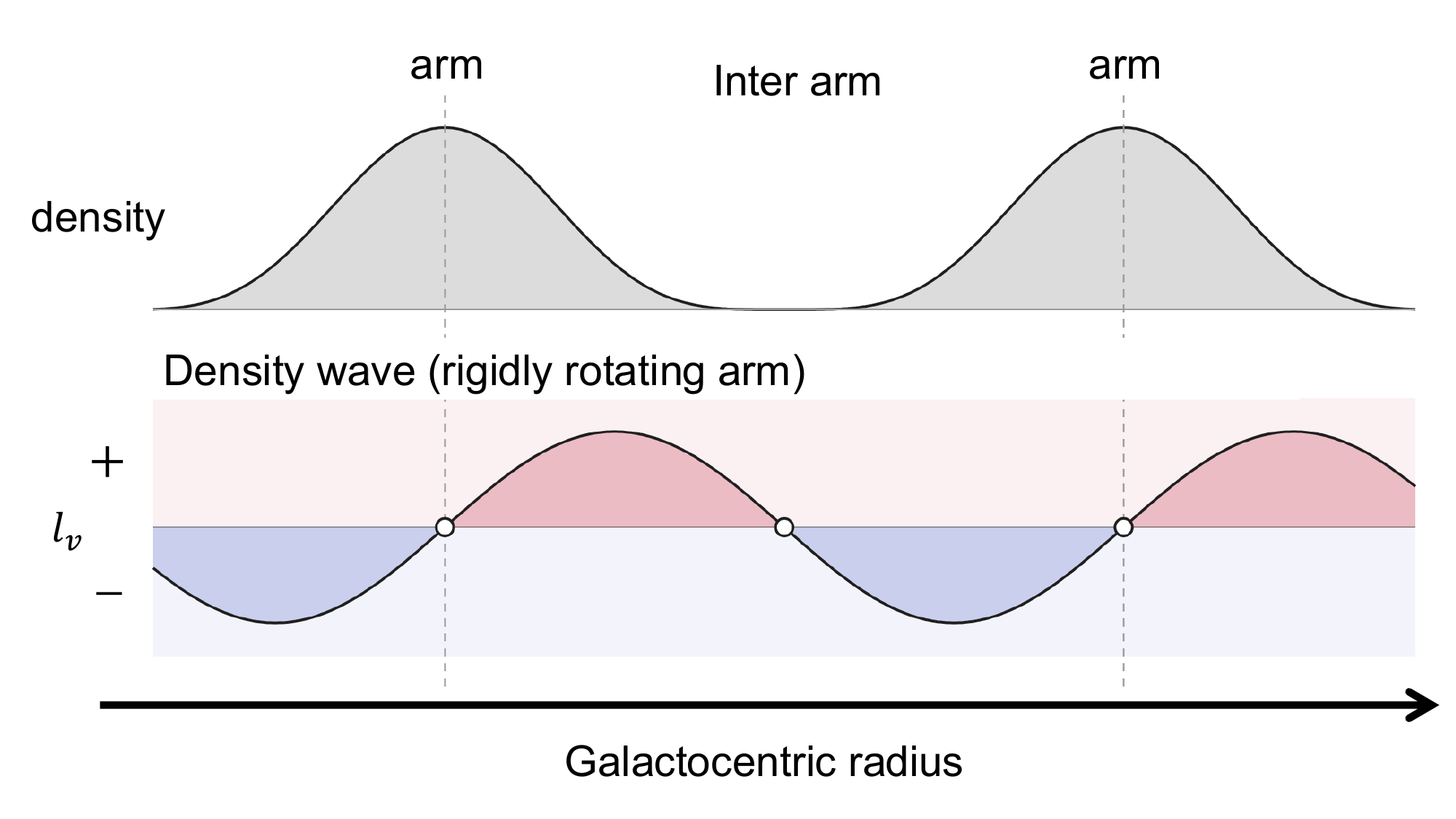}
  \caption{Schematic of the vertex deviation $\lv$ across two spiral arms; the curves are illustrative, not model output.
  \textit{Top:} surface density, with the two density maxima marked by dashed lines.
  \textit{Bottom:} for a density wave, $\lv$ is locked to the arm phase and passes through zero at each arm and again
  between the arms (open circles), so that it changes sign twice per arm spacing. The sense drawn here (negative on the inner side of an arm, positive on the outer side) is, in our sign convention, the one expected inside corotation; between corotation and the outer Lindblad resonance the signs are reversed \citep[whose sign convention of $\lv$ is opposite to ours]{Roca-Fabrega2014}.}
  \label{fig:schematic}
\end{figure}

\section{Introduction}\label{sec:intro}

Spiral arms are seen in the majority of disc galaxies in the local Universe \citep[e.g.][]{hart2016}, but their
dynamical nature is still under debate \citep[see the reviews by][]{dobbs2014,sellwood2022,hunt2025,Kawata2026}.
Several mechanisms have been proposed. In the classical density wave theory, spiral arms are
quasi-stationary waves that rotate rigidly with a single pattern speed \citep{lin1964}. Nearly rigidly rotating arms can also be driven by a bar, as described by standard manifold models, in which the arms rotate approximately with the bar \citep[e.g.][]{Romero-Gomez2007,athanassoula2009,Soler-Terricabras2026}. In contrast, dynamic/transient spiral arms seen in $N$-body simulations of isolated discs approximately co-rotate with the disc stars and are transient and recurrent \citep[e.g.][]{sellwood1984,wada2011,grand2012,baba2013}. 
Such transient spiral patterns have also been interpreted as the superposition of multiple modes with different pattern speeds \citep[e.g.][]{Sellwood2014}.

Recent high-resolution numerical simulations indicate that the dynamical nature of spiral arms depends on the properties of the galaxy and can vary with both time and radius within a single galaxy \citep{grand2026}. 
\citet{grand2026} analysed cosmological simulations of Milky Way-mass galaxies, and found that the radial dependence of the spiral-arm pattern speed can change on time-scales shorter than a Gyr. They also found that different types of spiral arms can be
present in a single disc at the same time. These studies raise the question of the nature of the Milky Way's spiral arms and whether it varies across the disc.

Spatially resolved stellar kinematics offer a way to address these questions. One useful diagnostic is the vertex deviation, $\lv$, defined as the tilt of the velocity ellipse in the plane of the Galactocentric radial and azimuthal velocities. In a steady axisymmetric disc, $\lv=0$ \citep[e.g.][]{binney2008,Dehnen1998}. For nearly rigidly rotating spiral patterns like the density wave theory, \citet{Roca-Fabrega2014} found that $\lv$ changes sign at or close to the density maxima of the spiral arms and also in the inter-arm regions. Thus, $\lv$ oscillates radially with a wavelength comparable to the radial separation between adjacent arms (see the schematic in Fig.~\ref{fig:schematic}). In contrast, in dynamic/transient spiral arms, $\lv$ does not necessarily change sign near the density maxima. Instead, N-body simulations show that $\lv$ can have positive, negative, or nearly zero around the spiral arms \citep{funakoshi2024}.

In the solar neighbourhood, $\lv$ has long been known to be non-zero, in particular for young stars
\citep[e.g.][]{Dehnen1998}.
The \Gaia mission \citep{GaiaCollaboration2016} has revolutionized the study of the kinematics of the Milky Way. Their data made it possible to map the velocity field of the Galactic disc over several kpc from the Sun, revealing large-scale non-axisymmetric streaming motions
\citep[e.g.][]{GaiaCollaboration2018,GaiaCollaboration2023b,hunt2025}.
Using \Gaia Data Release 3 (DR3), \citet{dmytrenko2025} mapped the orientation of stellar velocity ellipsoids across the Galactic plane using red giants and subgiants.

Focusing on individual spiral arms,
\citet{baba2018} measured the vertex deviation of classical Cepheids near the Perseus arm. \citet{funakoshi2024} extended this analysis and found positive $\lv$ on both sides of the Perseus arm and negative $\lv$ on both sides of the Outer arm \citep[see also][]{Liu2025}. Neither arm showed the change in sign of $\lv$ expected for rigidly rotating spiral arms. Comparing with N-body simulations, \citet{funakoshi2024} further discussed that the negative $\lv$ indicates the growth of the dynamic spiral arm, while the positive $\lv$ infers the disruption of the spiral arm. However, these estimates were obtained by combining Cepheids over a broad azimuthal range ($-50^\circ<\phi<30^\circ$) in regions defined relative to arm loci suggested by \citet{hou2021} and \citet{reid2019}. This approach depended on the adopted arm shapes and positions and described each extended region with a single $\lv$. These Cepheid measurements therefore did not provide a continuous two-dimensional map of $\lv$ or resolve variations along individual arms.

In this work, we use young giants to investigate the dynamical nature of the Milky Way's spiral arms by mapping the spatial variation of $\lv$ in the Galactic plane using \Gaia fourth data release \citep[DR4,][]{GaiaCollaboration2026DR4}. These stars are useful tracers of spiral structure because of their young ages, while their high luminosities allow them to be observed over a large part of the Galactic disc. They are also more numerous than Cepheids, providing denser spatial sampling \citep{poggio2025,poggio2026}. Using \Gaia DR4 kinematics, we measure $\lv$ in local regions without adopting arm shapes or positions in advance. We compare the resulting map with the stellar density distribution and proposed location of spiral arms \citep{reid2019} to examine how $\lv$ varies both across and along individual arms. In particular, we examine whether $\lv$ changes sign near density maxima and inter-arm region, as expected for nearly rigidly rotating density-wave patterns, and whether it takes either clear positive or negative values at the maxima, as seen in the dynamic spiral arms as presented in \citet{funakoshi2024}.
In Section~\ref{sec:data}, we describe the data and the tracers of spiral structure
used for comparison. Section~\ref{sec:method} describes the model. In Section~\ref{sec:results}, we present the maps of
$\lv$ and its profiles along lines of constant azimuth. We discuss the results in Section~\ref{sec:discussion}, and
Section~\ref{sec:summary} provides a summary.

\setcounter{section}{1}
\section{Data}\label{sec:data}

\subsection{Young-giant candidates}\label{sec:candidates}
We selected the young-giant star candidates from the catalogue of \citet{andrae2023}, which provides effective temperatures
$T_{\mathrm{eff}}$, surface gravities $\log g$, and metallicities [M/H] for about 175 million stars. These parameters
were derived using the XGBoost algorithm, which was trained on stars with stellar parameters from APOGEE (The Apache Point Observatory Galactic Evolution Experiment) DR17 \citep{Abdurro'uf2022}.
The input features are the low-resolution XP spectra of \textit{Gaia} DR3 \citep{GaiaCollaboration2023b,deangeli2023},
broad-band photometry including CatWISE \citep{marocco2021}, and the \Gaia DR3 parallax.

Following \citet[][their equation~1]{poggio2025} who selected young giants from \citet{andrae2023} catalogue, we selected the stars located in the region of the Kiel diagram defined
as follows:
\begin{align}
  &0.5 < \log g < 2.0, \\
  &C\,T_{\mathrm{eff}} + I_{\mathrm{L}} < \log g < C\,T_{\mathrm{eff}} + I_{\mathrm{R}},
\end{align}
where $C = 0.00192$~dex~K$^{-1}$, $I_{\mathrm{L}} = -8.3$~dex, and $I_{\mathrm{R}} = -7.3$~dex. Here, $\log g$ is in
dex and $T_{\mathrm{eff}}$ is in K. 

\subsection{\textit{Gaia} DR4 data and sample definition}\label{sec:dr4}

We identified the candidates of Section~\ref{sec:candidates} in \textit{Gaia} DR4 through the DR3--DR4 neighbourhood
table of the \Gaia archive, keeping for each DR3 source the probable match with the smallest angular distance. We then
adopted the \Gaia DR4 parallaxes, proper motions, their uncertainties and correlations, and line-of-sight velocities.

We defined the sample by applying the following cuts:
\begin{enumerate}
  \item An apparent magnitude $G < 17$, as in \citet{poggio2026}.
  \item A parallax signal-to-noise ratio $\varpi/\sigma_\varpi > 5$, where $\varpi$ is the parallax corrected for the
        parallax bias (Section~\ref{sec:zeropoint}). We removed the sources for which no parallax bias is provided in
        \textit{Gaia} DR4, and the sources flagged as having unreliable astrometry \citep{Hernandez2026DR4}.
  \item The metallicity--radius cut of \citet{poggio2025,poggio2026},
        $[\mathrm{M/H}] \geq -0.04\,(R/\mathrm{kpc}) - 1.25$, which removes metal-poor stars. We used the metallicities
        of \citet{andrae2023} for this cut. Here, $R$ is the Galactocentric radius computed with the solar position
        given in Section~\ref{sec:coordinates}.
  \item The removal of probable members of globular clusters, i.e. stars with a membership probability above 0.5 in
        the catalogue of \citet{vasiliev2021}, and of stars more distant than 3~kpc in the regions of the Magellanic
        Clouds defined by \citet{poggio2026},
\begin{align*}
&(275^\circ < l < 285^\circ \ \text{and}\ -38^\circ < b < -28^\circ)\\
\quad&\text{or}\quad
(292^\circ < l < 310^\circ \ \text{and}\ -47^\circ < b < -41^\circ).\nonumber
\end{align*}
  \item A line-of-sight velocity in \textit{Gaia} DR4 with an uncertainty of 10~km~s$^{-1}$ or less.
  \item The in-plane criterion of \citet[][their equation~13]{poggio2026},  
$\left| Z - Z_{\mathrm{med}} \right| < k\, h_z(R),$
        where $Z$ is the vertical coordinate of the star, $Z_{\mathrm{med}}$ is the median $Z$ of the stars within
        $\pm 1.5$~kpc of the star in $X$ and $Y$, and $h_z(R) = 74~\mathrm{pc}\, \exp[(R - R_0)/3.5~\mathrm{kpc}]$ is the
        scale height of the flared disc of \citet{poggio2026}. We adopted $k = 2$, whereas \citet{poggio2026} used
        $k = 0.85$. This cut keeps the stars close to the mid-plane of the warped disc, and reduces the contamination
        by the kinematically hot population.
  \item An azimuthal velocity $V_\phi > 100$~km~s$^{-1}$, which removes stars that clearly do not belong to the disc.
  \item A Galactocentric radius $R \geq 5$~kpc. This excludes the inner Galaxy, where the candidates are likely
        associated with the Galactic bar and bulge \citep[see the reviews by][]{Bland-Hawthorn2016,hunt2025}.
\end{enumerate}
The distances, Galactocentric radii, and velocities used in these cuts were computed from the inverse of the
corrected parallax. The cuts were applied in the order given above. The final sample contains 12\,899 stars.

\subsection{Parallax bias and astrometric uncertainties}\label{sec:zeropoint}
The parallaxes of \textit{Gaia} DR4 have a bias that depends on the magnitude, colour, and position of the source
\citep{Lindegren2026DR4}. We corrected the parallax of each star by subtracting \texttt{tentative\_parallax\_bias}, which was computed with the recipe of \citet{Lindegren2026DR4}. 

For each star, we constructed the covariance matrix of the parallax and proper motions from the uncertainties and
correlation coefficients. Since the formal astrometric uncertainties of \textit{Gaia} DR4
are underestimated \citep{Lindegren2026DR4,Hernandez2026DR4}, we multiplied the uncertainties of the parallax and of the
proper motions by a factor of 1.07 \citep{Lindegren2026DR4}. 
The parallax signal-to-noise ratio in Section~\ref{sec:dr4} was computed with the published uncertainty of the
parallax.

\subsection{Coordinates and definitions}\label{sec:coordinates}

We adopted $R_0 = 8.277$~kpc \citep{GRAVITYCollaboration2022} as the Galactocentric radius of the Sun, and $z_\odot = 20.8$~pc
\citep{bennett2019} as its vertical height above the Galactic mid-plane. For its
Galactocentric velocity, we used $\boldsymbol{v}_\odot = (11.1,\ 251.5,\ 8.59)$~km~s$^{-1}$ in the directions of the Galactic centre, Galactic rotation, and the north Galactic pole, respectively. The first component is from \citet{Schonrich2010}, while the latter two were derived from the proper motion of Sgr~A*, $(\mu_l,\mu_b)=(-6.411,-0.219)$~mas~yr$^{-1}$ \citep{reid2020}, assuming that Sgr~A* is at rest at the Galactic centre \citep{GaiaCollaboration2023a}.

We used Galactocentric cylindrical coordinates $(R, \phi, z)$, with azimuth $\phi$ which is zero towards the Sun from the
Galactic centre and increases in the direction of Galactic rotation. The velocity components $(V_R,V_\phi,V_z)$ are positive outwards, in the direction of rotation, and towards the north Galactic pole, respectively. The maps use heliocentric Cartesian coordinates $(X,Y)$, pointing towards the Galactic centre and $l=90^\circ$, respectively.

The vertex deviation is defined as follows:
\begin{equation}
  \lv = \frac{1}{2}\,\operatorname{atan2}\!\left(2\sigma^2_{R\phi},\ \sigma^2_{RR} - \sigma^2_{\phi\phi}\right),
  \label{eq:lv}
\end{equation}
where $\sigma^2_{ij}$ are the components of the in-plane velocity dispersion tensor. This
is the angle between the major axis of the velocity ellipse and the radial direction \citep[e.g.][]{Dehnen1998}. It
lies in $(-90^\circ, 90^\circ]$ and has the sign of the $V_R$--$V_\phi$ correlation, as in \citet{funakoshi2024}. We take $V_R$ to be positive outwards from the Galactic centre, so our sign convention for $\lv$ is opposite to that of \citet{Roca-Fabrega2014}, who take radial velocities to be positive inwards. We
also used the ellipticity of the velocity ellipse, which is defined as follows:
\begin{equation}
  \varepsilon = \frac{\sqrt{\left(\sigma^2_{RR} - \sigma^2_{\phi\phi}\right)^2 + 4\,\sigma^4_{R\phi}}}
                     {\sigma^2_{RR} + \sigma^2_{\phi\phi}}
              = \frac{\lambda_1 - \lambda_2}{\lambda_1 + \lambda_2},
  \label{eq:eps}
\end{equation}
where $\lambda_1 \geq \lambda_2$ are the eigenvalues of the tensor. The ellipse is round for
$\varepsilon \to 0$, and $\lv$ is then undefined.

\subsection{Tracers of spiral structure used for comparison}\label{sec:structures}

We compared the kinematics with the over-density of the young giants of our own sample, defined as
$\Delta_\Sigma = \Sigma_{\mathrm{loc}}/\Sigma_{\mathrm{mean}} - 1$ \citep[see][]{poggio2021},
where $\Sigma_{\mathrm{loc}}$ and $\Sigma_{\mathrm{mean}}$ are the locally and more broadly smoothed surface densities,
respectively. 
We identified each connected region with $\Delta_\Sigma>0.15$ as an over-density feature and assigned the neutral labels OD-1 to OD-19. 

We also used the spiral-arm model of \citet{reid2019} who used the high-mass star-forming regions (HMSFRs) to define the spiral arm locations. \citet{reid2019} used very long baseline interferometry (VLBI) parallaxes of masers associated with HMSFRs to model the spiral arms as logarithmic spiral segments.
The arm model of \citet{reid2019} adopts $R_0 = 8.15$~kpc, which differs from the value used in this paper
(Section~\ref{sec:coordinates}). We therefore transformed the arm loci and maser positions to heliocentric coordinates $(X,Y)$ and kept their positions relative to the Sun unchanged. This shifts the arm loci by 0.127~kpc relative to the Galactic centre. 

\par
\begin{figure*}
  \centering
  \includegraphics[width=\textwidth]{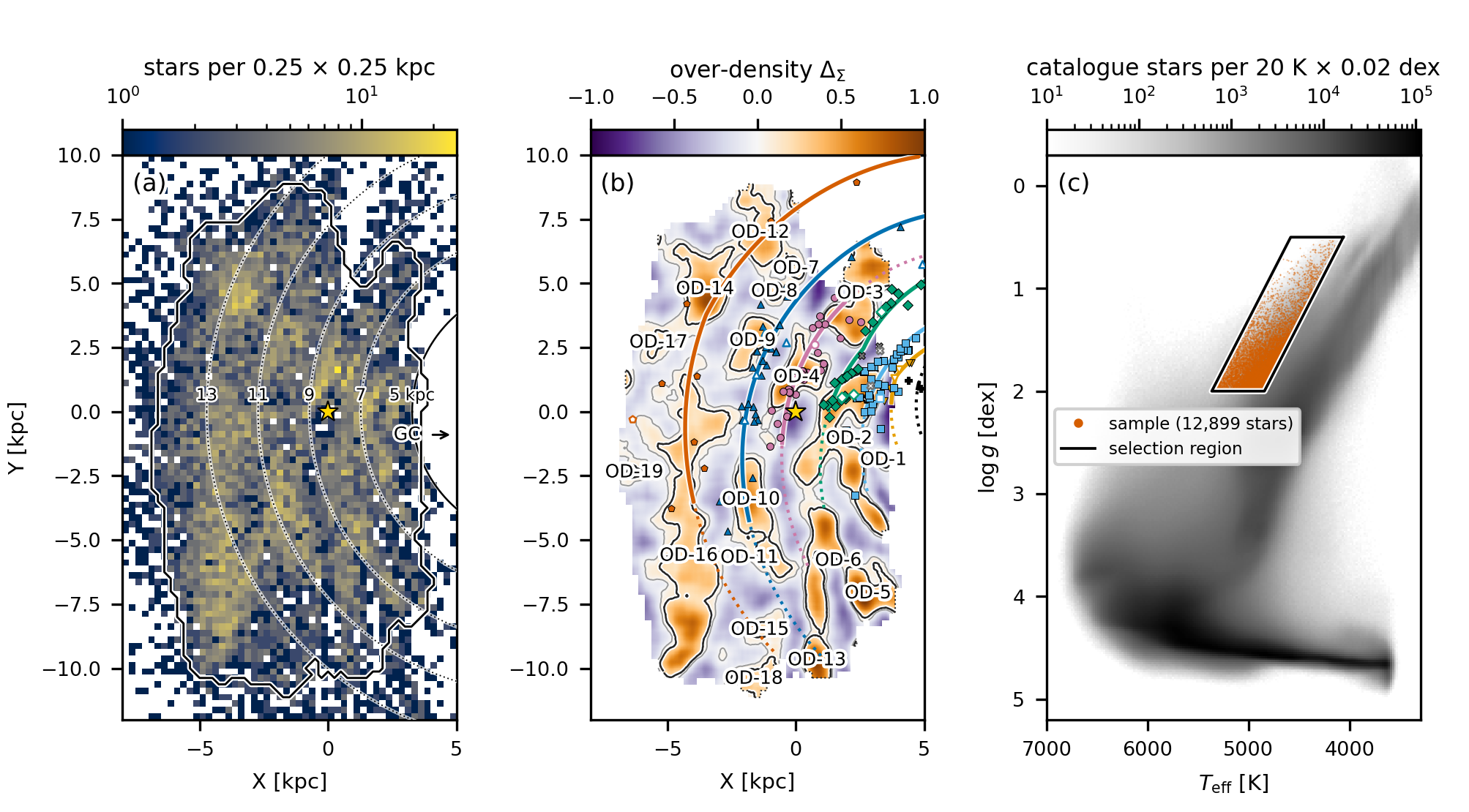}
  \caption{Overview of the sample and structures used for comparison.
  \textit{(a)} Face-on distribution of the sample (12\,899 stars) binned in $0.25\times0.25$~kpc. The black line marks the map boundary (at least 100 stars within the surrounding $2\times2$~kpc), and the solid and dotted lines mark Galactocentric radii of 5~kpc and of 7, 9, 11, and 13~kpc, respectively. The star marks the Sun and the arrow points towards the Galactic centre (GC). 
  \textit{(b)} 
  Structures used for comparison. Colour scale: over-density of the sample, $\Delta_\Sigma$
  (Section~\ref{sec:structures}), shown inside the boundary of the maps; black contours: $\Delta_\Sigma = 0.15$,
  defining the features OD-1--OD-19; thin grey
  contours: $\Delta_\Sigma = 0$. Coloured lines: spiral arms from \citet{reid2019}, with solid and dotted segments denoting the maser-constrained range and its extrapolation by $30^\circ$, respectively; from the inside out, 3-kpc (black), Norma (orange), Scutum--Centaurus (sky blue), Sagittarius--Carina (bluish green), Local (reddish purple), Perseus (blue), and Outer (vermilion). Symbols mark the masers of \citet{reid2019} in the colour of their assigned arm (plus signs, downward triangles, squares, diamonds, circles, upward triangles, and pentagons, in the same order); grey crosses mark masers not assigned to these arms. Open symbols have fractional parallax uncertainties $>0.2$.
  \textit{(c)} Selection in the Kiel diagram. Grey scale: number of stars from \citet{andrae2023}; black line: selection region (Section~\ref{sec:candidates}); orange dots: sample stars.}
  \label{fig:sample}
\end{figure*}

\medskip
\noindent
Fig.~\ref{fig:sample} shows the face-on distribution of our sample, the over-density structures and spiral arms proposed by \citet{reid2019}, and the selection
region in the Kiel diagram.

Panel~(b) shows the $\Delta_\Sigma=0.15$ and $0$ contours together with the spiral arms and HMSFRs of \citet{reid2019}. The $\Delta_\Sigma=0$ contour traces the broader density structure, and some over-densities that are separate at $\Delta_\Sigma=0.15$, such as OD-10 and OD-11, appear connected at this level. Around OD-4, the $\Delta_\Sigma=0$ contour extends towards $X\simeq-1$~kpc and $Y<0$ in an arm-like shape; a similar feature is visible in the young-giant density map of \citet{poggio2025}.

The over-densities partly overlap with regions where the HMSFRs of \citet{reid2019} are concentrated, for example near OD-2 and OD-4, although the two distributions do not coincide everywhere. In the following analysis, we therefore compare the $\lv$ map with the over-densities and the \citet{reid2019} spiral-arm tracers separately, without assuming how the individual over-densities connect into continuous spiral arms.

\section{Method}\label{sec:method}

We inferred the velocity distribution of the disc as a function of position using a hierarchical Bayesian
forward model. In this model, we described the mean velocity and the velocity dispersion tensor as smooth fields in the
Galactic plane. The likelihood was written for the observed quantities, i.e. the parallax, the
 two proper-motion components, and the line-of-sight velocity of each star. 
The vertex deviation $\lv$ and the ellipticity $\varepsilon$ were derived from the posterior distribution of the fields. 

\subsection{Likelihood}\label{sec:likelihood}

For star $i$, the data are the parallax $\varpi_i$ and the vector $\boldsymbol{o}_i = (\mu_{\alpha*},\, \mu_\delta,\, v_{\mathrm{los}})_i$,
where $\mu_{\alpha*}$ and $\mu_\delta$ are the proper-motion components in right ascension and declination,
respectively, and $v_{\mathrm{los}}$ is the line-of-sight velocity. We write $\boldsymbol{y}_i = (\varpi_i, \boldsymbol{o}_i)$. We assumed that the errors are
Gaussian with a $4 \times 4$ covariance matrix $\mathsf{C}_i$. 

For a star at Galactic coordinates $(l_i,b_i)$ at heliocentric distance $d$, the Galactocentric cylindrical velocity $\boldsymbol{v}=(V_R,V_\phi,V_z)$ is
\begin{equation}
  \boldsymbol{v} = \mathsf{A}_i(d)\,\boldsymbol{o} + \boldsymbol{b}_i(d) ,
  \label{eq:affine}
\end{equation}
where $\boldsymbol{o}$ contains the true proper motions and line-of-sight velocity. The matrix $\mathsf{A}_i(d)$ converts these quantities to velocity components in the cylindrical basis at the star's position, and $\boldsymbol{b}_i(d)$ is the Sun's Galactocentric velocity expressed in the same basis. The projected position in heliocentric coordinates $(X,Y)$ is $\boldsymbol{x}_i(d)=d\cos b_i\,(\cos l_i,\sin l_i)$.

We assumed that the velocities at the position $\boldsymbol{x}$ follow a mixture of three Gaussian distributions as
follows:
\begin{equation}
\begin{aligned}
  p(\boldsymbol{v} \mid \boldsymbol{x}, \theta) ={}&
  \left[1 - f(\boldsymbol{x})\right] \Bigl\{ \left[1 - w(\boldsymbol{x})\right]
  \mathcal{N}\!\left(\boldsymbol{v};\, \boldsymbol{\mu}(\boldsymbol{x}),\, \mathsf{\Sigma}(\boldsymbol{x})\right) \\
  &+ w(\boldsymbol{x})\, \mathcal{N}\!\left(\boldsymbol{v};\, \boldsymbol{\mu}_{\mathrm{w}}(\boldsymbol{x}),\, \mathsf{\Sigma}_{\mathrm{w}}\right) \Bigr\}
  + f(\boldsymbol{x})\, \mathcal{N}\!\left(\boldsymbol{v};\, \boldsymbol{\mu}_{\mathrm{h}},\, \mathsf{\Sigma}_{\mathrm{h}}\right) ,
  \label{eq:mixture}
\end{aligned}
\end{equation}
where $\mathcal{N}(\boldsymbol{v}; \boldsymbol{m}, \mathsf{V})$ denotes a Gaussian with mean $\boldsymbol{m}$ and
covariance $\mathsf{V}$, and $\theta$ denotes all parameters of the model, i.e. those that describe
$\boldsymbol{\mu}(\boldsymbol{x})$, $\mathsf{\Sigma}(\boldsymbol{x})$, $f(\boldsymbol{x})$, $w(\boldsymbol{x})$,
$\boldsymbol{\mu}_{\mathrm{w}}(\boldsymbol{x})$, $\mathsf{\Sigma}_{\mathrm{w}}$, $\boldsymbol{\mu}_{\mathrm{h}}$,
and $\mathsf{\Sigma}_{\mathrm{h}}$. The first term is the cold component, which describes the young disc
(Section~\ref{sec:fields}). The second and third terms describe the kinematically warm and hot populations
(Section~\ref{sec:hot}); $f$ is the fraction of hot stars, and $w$ is the fraction of warm stars among the
remaining stars. The fields $\boldsymbol{\mu}$, $\mathsf{\Sigma}$, $f$, and $w$ are defined on a spline grid
in the Galactic plane. We assumed that the velocity distribution at a given projected position was independent
of height.

We integrate analytically over the star's true velocity at fixed $d$. This gives a mixture of three
four-dimensional Gaussian distributions for the data:
\begin{equation}
  p(\boldsymbol{y}_i \mid d, \theta) =
  \sum_{n=1}^{3} \pi_n\!\left(\boldsymbol{x}_i(d)\right)\,
  \mathcal{N}\!\left(\boldsymbol{y}_i;\, \boldsymbol{m}_{in}(d),\, \mathsf{C}_i + \mathsf{T}_{in}(d)\right) ,
  \label{eq:like_d}
\end{equation}
where $n = 1$, 2, and 3 denote the cold, warm, and hot components of equation~(\ref{eq:mixture}), and their
weights are $\pi_1 = (1 - f)(1 - w)$, $\pi_2 = (1 - f)\,w$, and $\pi_3 = f$, respectively. The mean and the additional covariance are given as follows:
\begin{equation}
  \boldsymbol{m}_{in}(d) =
  \begin{pmatrix}
    1/d \\
    \mathsf{A}_i^{-1} \left(\boldsymbol{\mu}_n - \boldsymbol{b}_i\right)
  \end{pmatrix} , \qquad
  \mathsf{T}_{in}(d) =
  \begin{pmatrix}
    0 & \boldsymbol{0}^{\mathsf{T}} \\
    \boldsymbol{0} & \mathsf{A}_i^{-1}\, \mathsf{\Sigma}_n\, \mathsf{A}_i^{-\mathsf{T}}
  \end{pmatrix} ,
  \label{eq:meancov}
\end{equation}
where $\mathsf{A}_i$ and $\boldsymbol{b}_i$ are evaluated at the distance $d$. The parameters $\boldsymbol{\mu}_n$ and
$\mathsf{\Sigma}_n$ are the mean velocity and velocity covariance of component $n$ at the position $\boldsymbol{x}_i(d)$. At fixed $d$, $\boldsymbol{m}_{in}$ gives the mean of the observables for component $n$. The matrix $\mathsf{T}_{in}$ gives their covariance due to the component's intrinsic velocity dispersion. We add the measurement-error covariance to obtain the covariance of the observed data for that component.

We integrated the conditional likelihood over distance using a uniform prior $p(d)=1/d_{\max}$ for $0<d\leq d_{\max}$, with $d_{\max}=15$~kpc:
\begin{equation}
  p(\boldsymbol{y}_i \mid \theta) =
  \int_0^{d_{\max}} p(d)\,p(\boldsymbol{y}_i \mid d,\theta)\,\mathrm{d}d .
  \label{eq:marg}
\end{equation}
The integral was evaluated numerically on a separate distance grid for each star. Each grid covered distances for which $1/d$ was within $8\sigma_\varpi$ of the measured parallax. The parallax spacing was $\sigma_\varpi/4$, with a maximum distance step of $0.25$~kpc.

The resulting sample likelihood is
\[
  \mathcal{L}(\theta)=\prod_i p(\boldsymbol{y}_i\mid\theta).
\]

\subsection{Velocity fields and their prior}\label{sec:fields}

The cold component has mean velocity $\boldsymbol{\mu}(\boldsymbol{x})=(\mu_R(\boldsymbol{x}),\mu_\phi(\boldsymbol{x}),\mu_z(\boldsymbol{x}))$. Its covariance matrix $\mathsf{\Sigma}(\boldsymbol{x})$ contains a $2\times2$ block for $(V_R,V_\phi)$ and the vertical velocity variance $\sigma_z^2$. We set the covariances between $V_z$ and the in-plane velocities to zero.
Although we do not interpret vertical motions in this paper, we allow $\mu_z$ and $\sigma_z$ to vary with $\boldsymbol{x}$, since an incorrect model of the vertical velocity distribution could bias the distance inference through its effect on the predicted proper motions in Galactic latitude.

We used a Cholesky parametrization for the in-plane velocity covariance:
\begin{equation}
  \begin{pmatrix}
    \sigma^2_{RR}    & \sigma^2_{R\phi} \\
    \sigma^2_{R\phi} & \sigma^2_{\phi\phi}
  \end{pmatrix}
  = \mathsf{L}\,\mathsf{L}^{\mathsf{T}} , \qquad
  \mathsf{L} =
  \begin{pmatrix}
    \mathrm{e}^{s_R} & 0 \\
    \kappa           & \mathrm{e}^{s_\phi}
  \end{pmatrix} .
  \label{eq:cholesky}
\end{equation}
This parametrization ensures that the covariance matrix is positive definite. We set the vertical velocity dispersion to $\sigma_z=\mathrm{e}^{s_z}$. The vertex deviation is calculated from the in-plane covariance using equation~(\ref{eq:lv}).

The cold component is described by seven spatial fields, $F_j \in \{\mu_R,\ \mu_\phi,\ \mu_z,\ s_R,\ \kappa,\ s_\phi,\ s_z\}$. We represented each field as
\begin{equation}
  F_j(\boldsymbol{x}) = \sum_{m=1}^{M} c_{jm}\, B_m(\boldsymbol{x}) ,
  \label{eq:spline}
\end{equation}
where $c_{jm}$ are the coefficients and $B_m$ are cubic B-spline basis functions defined on a square grid in heliocentric coordinates $(X,Y)$. 
The grid covers $|X|, |Y| \leq 16$~kpc with a knot spacing of $h=0.5$~kpc. We used $M=4489$ coefficients per field.

We used a thin-plate penalty \citep{wahba1990} to favour smooth deviations from a reference model. The smoothness part of the prior is
\begin{equation}
\begin{aligned}
  p(F_j \mid \tilde{\rho}_j) \propto \exp\Bigl\{ -\frac{1}{2 \tilde{\rho}_j^2}
  \int \Bigl[ \left(\partial_X^2 \varphi_j\right)^2 +& 2 \left(\partial_X \partial_Y \varphi_j\right)^2\\
  +& \left(\partial_Y^2 \varphi_j\right)^2 \Bigr] \mathrm{d}X\, \mathrm{d}Y \Bigr\}.  
  \label{eq:prior}
\end{aligned}
\end{equation}
where $\varphi_j=[F_j-F_j^{(0)}(R)]/u_j$, $u_j$ is a fixed scale listed in Table~\ref{tab:priors}. The reference model is axisymmetric with zero radial--azimuthal covariance.
This prior penalizes the curvature of $\varphi_j$, but not its value or its gradient. We applied a discrete form of this penalty to the spline coefficients of each field, and added a weak penalty on the
coefficient values to make the prior proper. The implementation is described in Appendix~\ref{app:reference}.

For each of the seven fields, $\tilde{\rho}_j$, the strength of the prior, is a free parameter with a uniform prior:
\begin{equation}
  \ln \tilde{\rho}_j \sim \mathcal{U}\!\left(\ln 0.05,\ \ln 50\right) .
  \label{eq:hyper}
\end{equation}
We included the $\tilde{\rho}_j$-dependent normalization of equation~(\ref{eq:prior}) in the posterior, allowing the data to determine $\tilde{\rho}_j$. Each field has a single $\tilde{\rho}_j$ over the whole map, so the prior smoothing strength does not vary spatially.

\subsection{Kinematically warm and hot populations}\label{sec:hot}

The candidates include stars that do not belong to the cold young disc, likely including older stars that enter
the selection region of the Kiel diagram. We modelled these stars as two separate populations, a warm and a hot
one, rather than as a small number of outliers.

For simplicity, we assumed that the hot population has a spatially constant Gaussian velocity distribution,
\begin{equation}
  \boldsymbol{\mu}_{\mathrm{h}} = (0,\ v_{\mathrm{h}},\ 0) , \qquad
  \mathsf{\Sigma}_{\mathrm{h}} = \operatorname{diag}\!\left(\sigma_{\mathrm{h},R}^2,\ \sigma_{\mathrm{h},\phi}^2,\ \sigma_{\mathrm{h},z}^2\right) ,
  \label{eq:hot}
\end{equation}
which forms the third component of equation~(\ref{eq:mixture}). The warm population follows the mean velocity
of the cold component with a constant offset in the azimuthal direction, and has spatially constant velocity
dispersions without a tilt:
\begin{equation}
  \boldsymbol{\mu}_{\mathrm{w}}(\boldsymbol{x}) = \boldsymbol{\mu}(\boldsymbol{x}) + (0,\ \delta_{\mathrm{w}},\ 0) , \qquad
  \mathsf{\Sigma}_{\mathrm{w}} = \operatorname{diag}\!\left(\sigma_{\mathrm{w},R}^2,\ \sigma_{\mathrm{w},\phi}^2,\ \sigma_{\mathrm{w},z}^2\right) .
  \label{eq:warm}
\end{equation}
The fractions of the two populations vary with position as
\begin{equation}
\operatorname{logit} f(\boldsymbol{x}) = c_0 + g(\boldsymbol{x}), \qquad
\operatorname{logit} w(\boldsymbol{x}) = c_{\mathrm{w}} + g_{\mathrm{w}}(\boldsymbol{x}),
\label{eq:fraction}
\end{equation}
where $\operatorname{logit} f=\ln[f/(1-f)]$, $c_0$ and $c_{\mathrm{w}}$ are free parameters, and $g(\boldsymbol{x})$
and $g_{\mathrm{w}}(\boldsymbol{x})$ are represented and regularized in the same way as the velocity fields, with
$\tilde{\rho}=1$ fixed. The priors are listed in Table~\ref{tab:priors}. The priors on the velocity dispersions
are centred on 30, 30, and 15~km~s$^{-1}$ for the warm component and on 100~km~s$^{-1}$ for the hot component,
which keeps the three components distinct.

\subsection{Sampling}\label{sec:sampling}

The model has 40\,418 parameters, all but 17 of which are spline coefficients of the velocity-moment and fraction fields. We sampled the posterior using the No-U-Turn Sampler \citep{Hoffman2011} implemented in NumPyro \citep{Phan2019}, with automatic differentiation provided by JAX \citep{bradbury2018}. We used a non-centred parametrization for the spline coefficients \citep{papaspiliopoulos2007}.

We validated the method using mock data with the same sky positions and error covariances as the observed stars. The smooth model attenuates variations in $\lv$ on scales of a few kpc: for a 2.5-kpc wavelength, a $20^\circ$ variation was recovered with the correct phase and about three quarters of its true amplitude at $R < 13$ kpc, and about 0.4 of it at $R = 13$–16 kpc. No spurious sign changes were found when the true $\lv$ was zero everywhere. We therefore expect small-scale variations in the inferred $\lv$ to be underestimated and do not correct for this attenuation.

\section{Results}\label{sec:results}

\subsection{Maps of the vertex deviation and the ellipticity}\label{sec:maps}

\begin{figure*}
  \centering
  \includegraphics[width=\textwidth]{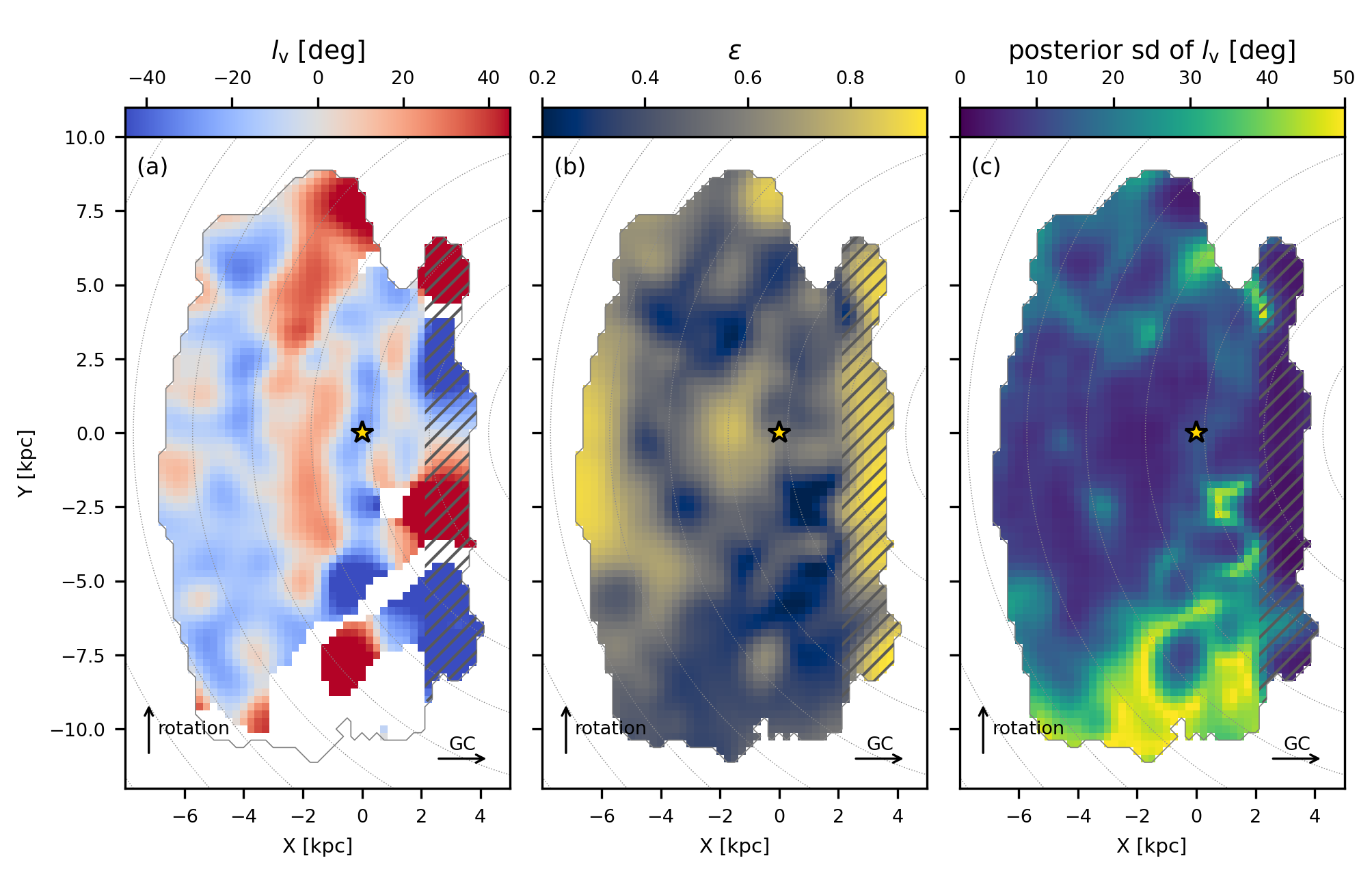}
  \caption{Maps of the velocity ellipse of the young disc.
\textit{(a)} Posterior mean of the vertex deviation $\lv$. White cells indicate positions where the sign of $\lv$ is ambiguous.
\textit{(b)} Posterior mean of the ellipticity $\varepsilon$.
\textit{(c)} Posterior standard deviation of $\lv$.
In all panels, the star marks the Sun, and the arrows indicate Galactic rotation and the direction towards the Galactic centre (GC). The dotted circles are spaced by 2~kpc in Galactocentric radius. The hatched region at $X>2$~kpc lies close to the $R\geq5$~kpc selection boundary and has the high fractions of hot components; we therefore do not interpret the values in this region.}
  \label{fig:mainmap}
\end{figure*}

Fig.~\ref{fig:mainmap} shows the main result of this paper: maps of the velocity ellipse of the young disc. For each posterior draw, we evaluated the velocity-dispersion fields and computed $\lv$ and $\varepsilon$ using equations~(\ref{eq:lv}) and (\ref{eq:eps}). 

Panel (a) shows the posterior mean of $\lv$, accounting for its $180^\circ$ periodicity. We left blank the positions where the posterior spans the $\pm90^\circ$ boundary, defined as both $P(\lv>45^\circ)$ and $P(\lv<-45^\circ)$ being at least 0.10. 
Panel (b) shows the posterior mean of $\varepsilon$, which measures the elongation of the velocity ellipse. The
ellipse is round for $\varepsilon = 0$, and it becomes more elongated as $\varepsilon$ increases. Panel (c) shows the
posterior standard deviation of $\lv$. 
We mark the region $X>2$~kpc in all panels as one to be interpreted with caution. This region lies close to the $R\geq5$~kpc selection boundary and has the highest fitted fractions of warm and hot stars. The large values of $\lv$ in this region are not driven by stars with large parallax uncertainties, but may be affected by systematics associated with the selection boundary that are not captured by our model. We therefore do not interpret the values in this region.

Panel (a) of Fig.~\ref{fig:mainmap} shows that $\lv$ is not uniform over the map.
Excluding the hatched region ($X > 2$~kpc), the posterior mean lies between $-25^\circ$ and $+25^\circ$ at 80 per cent of the remaining positions.

The sign of $\lv$ shows a broad dependence on Galactocentric radius.
The map shows an extended region of positive $\lv$, spanning a wide range of azimuth and approximately $R\approx9.5$--12~kpc, with predominantly negative $\lv$ beyond it. They do not generally follow constant $R$, and in some places they appear to be roughly parallel to the $Y$ axis. 

At smaller radii, the sign of $\lv$ also alternates.
At $|Y| \lesssim 2.5$~kpc, the posterior mean is negative at $-1 \lesssim X \lesssim 0$~kpc, weakly positive at $0.5 \lesssim X \lesssim 1.5$~kpc, and negative again at $X \gtrsim 1.5$~kpc. Together with the positive band at larger radii, this forms stripes of alternating sign along the $X$ direction in 2-3~kpc wavelength.

Panel (b) shows that $\varepsilon$ is also not uniform over the map. Regions of large and
small $\varepsilon$ alternate on scales of a few kpc. 

Panel (c) shows that the uncertainty of $\lv$ varies over the map. $\lv$ is well constrained around the Sun and over a
wide region on its outer side, while the uncertainty is large at $Y \lesssim -7$~kpc. In addition, the uncertainty tends to be large along narrow stripes, for example at the region of $Y>2.5$~kpc and $X<0$~kpc. These stripes run along the
boundaries between regions of large positive and large negative $\lv$ in panel (a), and along the white cells, where
$\lv$ is close to $\pm 90^\circ$ and its sign is ambiguous.

\begin{figure*}
  \centering
  \includegraphics[width=\textwidth]{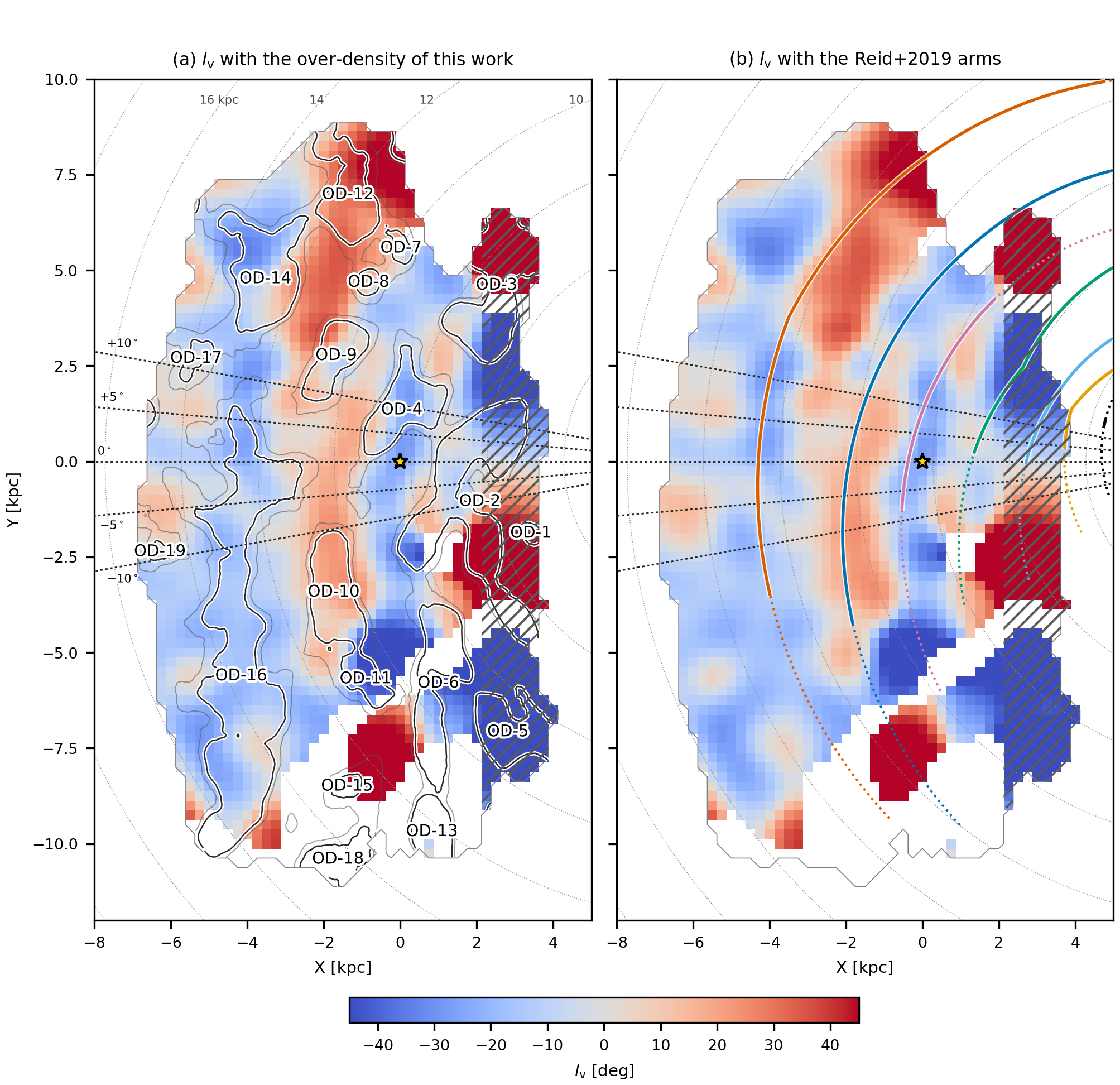}
  \caption{Vertex deviation compared with the tracers of spiral structure.
  Both panels show the posterior mean of $\lv$, as in Fig.~\ref{fig:mainmap}(a).
  \textit{(a)} The contours show the same over-density of our sample as in Fig.~\ref{fig:sample}(b).
  \textit{(b)} The coloured lines show the spiral-arm model of \citet{reid2019}, with the same colours as in
  Fig.~\ref{fig:sample}(b). From the inner to the outer Galaxy, these are the 3-kpc, Norma, Scutum--Centaurus,
  Sagittarius--Carina, Local, Perseus, and Outer arms. The solid lines indicate the range constrained by HMSFRs, and the
  dotted lines indicate extrapolations.
  The dotted circles are spaced by 2~kpc in Galactocentric radius.
   The dashed lines mark $\phi=-10^\circ$, $-5^\circ$, $0^\circ$, $+5^\circ$, and $+10^\circ$, along which the profiles in Fig.~\ref{fig:profiles} are computed.}
  \label{fig:structures}
\end{figure*}

Fig.~\ref{fig:structures} compares the map of $\lv$ with the two tracers of spiral structure described in
Section~\ref{sec:structures}. Panel (a) shows that the over-density features are not associated with a single sign of $\lv$. Some features, such as OD-11 and OD-16, lie in regions of negative $\lv$, while others, such as OD-10 and OD-12, lie in regions of positive $\lv$. The sign can also vary within individual features. In OD-14, $\lv$ changes from positive on the inner side to negative on the outer side, whereas OD-4 and OD-7 to 9 shows the opposite change.

Panel (b) shows that the spiral arms of \citet{reid2019} pass through regions with different signs of $\lv$. The Perseus arm passes through the band of positive $\lv$, while the Outer arm lies in the negative region beyond this band within $-5 ~\mathrm{kpc}<Y<3$~kpc, as seen in \citet{funakoshi2024}. The Local arm passes through a region of negative $\lv$, as seen in \citet{Liu2025}. At smaller radii, the Sagittarius arm passes through a region of slightly positive $\lv$ \citep{Liu2025}.

\subsection{Profiles along lines of constant azimuth}\label{sec:profiles}

\begin{figure*}
  \centering
  \includegraphics[width=\textwidth]{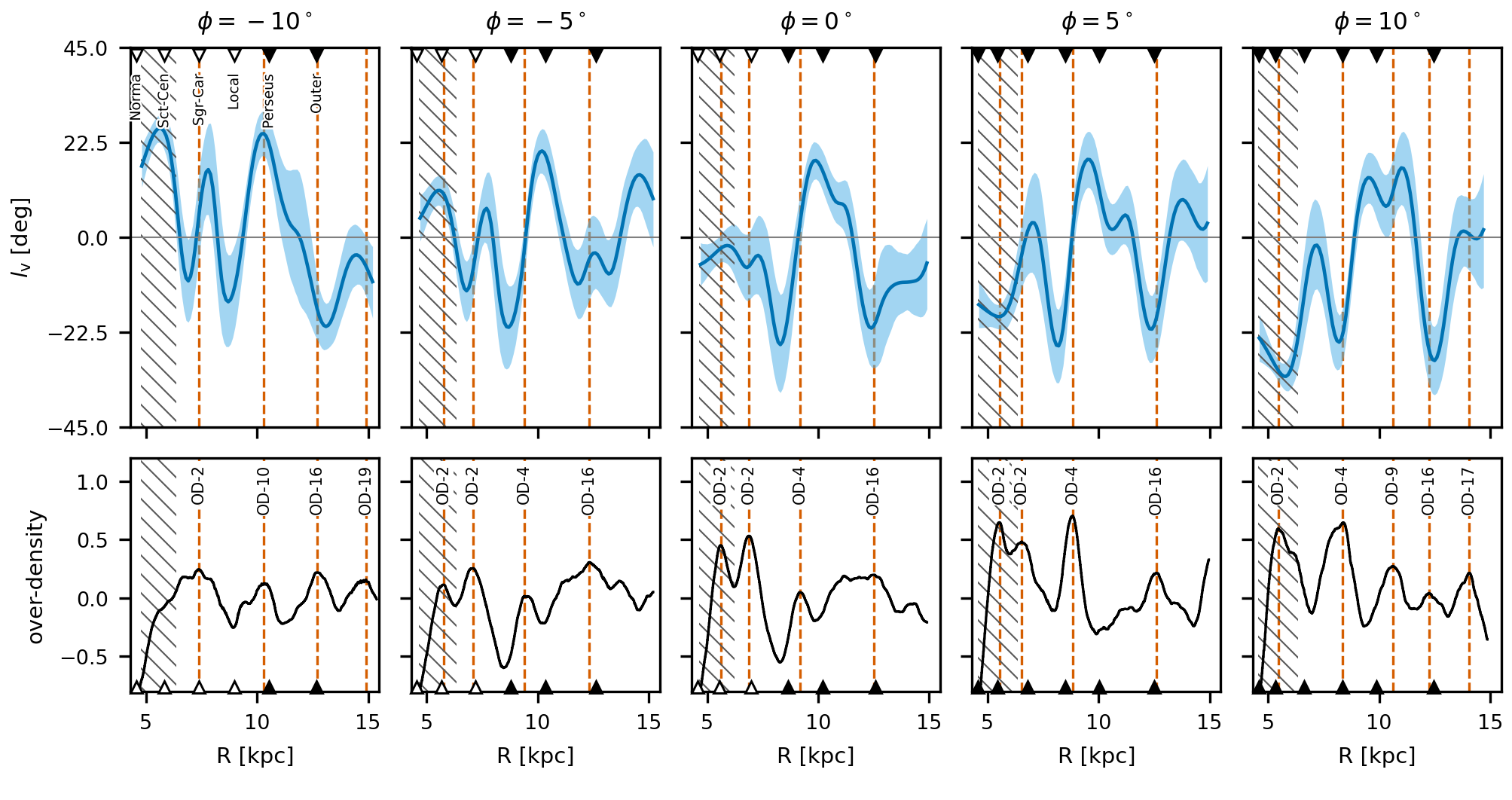}
  \caption{Profiles along the five constant-azimuth lines shown in Fig.~\ref{fig:mainmap}, as a function of
  Galactocentric radius $R$.
  \textit{Upper panels:} vertex deviation $\lv$. The solid line shows the posterior mean,
  and the shaded region shows the 68 per cent band. 
  \textit{Lower panels:} over-density $\Delta_\Sigma$ of our sample along the line, with the same arm crossings
  at the bottom. The labels give the over-density features of Fig.~\ref{fig:structures}(a).
   In all rows, the vertical dashed lines show the positions of the over-density peaks. The triangles indicate the radii at which the line crosses
  the arms of \citet{reid2019}; filled triangles denote crossings within the range constrained by masers, and
  open triangles denote crossings of extrapolated segments. Regions hatched with lines indicate
  $X > 2$~kpc in Fig.~\ref{fig:mainmap}.}
  \label{fig:profiles}
\end{figure*}

Fig.~\ref{fig:profiles} shows the radial profiles of $\lv$ along five lines at different azimuthal angles, $\phi=-10^\circ$, $-5^\circ$, $0^\circ$, $+5^\circ$, and $+10^\circ$, shown in Fig.~\ref{fig:structures}.
The top row shows $\lv$ of the cold component. The solid line shows the posterior mean, and the shaded regions show the 68 per cent bands. The bottom row shows the over-density of our sample along the line.

In all rows, the vertical dashed lines show the positions of the local maxima of $\Delta_\Sigma$, labelled with the over-density features of Fig.~\ref{fig:structures}(a) to which they
belong. The triangles indicate the radii at which
the line crosses the arms of \citet{reid2019}. Filled triangles denote crossings
within the range constrained by masers, and open triangles denote crossings of extrapolated segments (dotted curves
in Fig.~\ref{fig:structures}). The hatched regions indicate the ranges of $R$ with $X > 2$~kpc in Fig.~\ref{fig:mainmap}, which we do not
interpret.

The profiles of $\lv$ show a similar radial pattern along all five azimuths.
Inside $R\approx10$~kpc, $\lv$ rises around $R\approx7.5$~kpc and
falls to a minimum around $R\approx8.5$~kpc.
It then becomes positive around $R\approx10$~kpc on all five lines.
Beyond this radius, it falls to negative values around $R\approx12.5$~kpc and goes up again towards the outer edge of the profiles.
This common radial pattern corresponds to the stripes of alternating sign in Fig.~\ref{fig:mainmap}(a).

The phase of this pattern relative to the density maxima differs between the inner and the outer parts.
Inside $R\approx10$~kpc, $\lv$ tends to pass through zero close to the density maxima.
At the density maximum of OD-4 on $\phi=-5^\circ,0^\circ,$ and $+5^\circ$, $\lv$ changes from negative to positive, and its minimum
and maximum lie on either side of this radius.
Around the density maximum of OD-2 on $\phi=-10^\circ,-5^\circ,$ and $+5^\circ$, $\lv$ also goes up through values close to zero,
although this inner part of the oscillation is relatively weak.
The radial scale of one up-and-down cycle of $\lv$, about 2.5~kpc, is comparable to the separation of OD-2 and OD-4.
In contrast, outside $R\approx10$~kpc the density maxima coincide with the extrema of $\lv$.
The density maximum of OD-16 lies at the minimum of $\lv$ on all five lines, and the
density maxima of OD-10 
and OD-9 (on $\phi=-10^\circ$ and $+10^\circ$) lie at its maximum.
Between these radii, $\lv$ changes sign only once.

This difference is not caused by the resolution of our method. In the test with mock data, a variation of $\lv$ with a wavelength of 2.5~kpc and an amplitude of $20^\circ$
is recovered with the correct phase and about three quarters of its amplitude at $R<13$~kpc.
This demonstrates that an oscillation like the one inside $R\approx10$~kpc would have been detected
around OD-16 if it were present there.

Looking at the triangle markers, the signs of $\lv$ at the Perseus and Outer arms agree with those found by \citet{funakoshi2024} for classical Cepheids, although the absolute values in our measurements are smaller. The measurements differ in several respects. \citet{funakoshi2024} combined Cepheids over $-50^\circ<\phi<30^\circ$ along each arm, whereas we evaluate $\lv$ locally at individual azimuths. They also adopted slightly different loci for the Perseus and Outer arms, guided by the distribution of Cepheids.

\section{Discussion}\label{sec:discussion}

\subsection{Vertex deviation trends for the different types of spiral arms}\label{sec:predictions}

The relation between $\lv$ and a spiral arm depends on the nature of the arm.
For a nearly rigidly rotating spiral pattern, and hence corotates with the disc stars only at the corotation
radius (CR), \citet{Roca-Fabrega2014} found that $\lv$ changes sign at the density maxima and in the inter-arm regions. Hence, $\lv$ oscillates radially with a wavelength comparable to the radial separation between arms.
Hereafter, we refer to such spiral arms as density waves \citep{lin1964}, and to this relation between $\lv$ and the
density as density-wave-like behaviour. They also showed that the direction of the sign change reverses across the corotation radius (CR) .
A similar $l_v$ pattern is found for bar-driven spiral arms in the models studied by  \citet{Roca-Fabrega2014}, including an N-body model in which the bar and spiral arms rotate at approximately the same pattern speed.

Dynamic spiral arms co-rotate approximately with the disc material and evolve through phases of growth and disruption \citep[e.g.][]{baba2013,baba2018}. In an unbarred $N$-body model with co-rotating arms, \citet{Roca-Fabrega2014} found weak periodic variations in $\lv$ but no clear relation to the density structures. \citet{funakoshi2024} further showed with an $N$-body simulation that the sign of $\lv$ at an arm is associated with whether the arm is growing or being disrupted, and $\lv$ can have almost zero at the transition between the growth and disruption phases.

\subsection{Density wave}\label{sec:dwlike}

Inside $R\approx10$~kpc, the relation between $\lv$ and the density shows the density-wave-like behaviour. $\lv$ changes from positive to negative between OD-2 and OD-4, and from negative to positive with increasing $R$ at the density maximum
of OD-4 (Fig.~\ref{fig:profiles}).
Around the density maximum of OD-2, $\lv$ also goes up through around zero from inside to outside, 
although this part of the pattern is only weakly seen in $-10^\circ<\phi\leq5^\circ$.
The radial scale of this oscillation, about 2.5~kpc, is comparable to the separation of OD-2 and OD-4.
Thus, the relation between $\lv$ and the density in this region resembles that expected for a density-wave
spiral in both the phase and the wavelength.

To verify that a density wave can produce a similar oscillation of $\lv$ and that our method applied with \Gaia DR4 can resolve it, we fitted mock data generated from a test-particle model with a rigidly rotating two-armed spiral, following \citet{dehnen2000}. 
We adopted the pattern speed of 15~km~s$^{-1}$~kpc$^{-1}$, placing our map between the inner Lindblad resonance (ILR; $R=4.7$~kpc) and the CR ($R=16.0$~kpc). Details of the model and mock data are given in Appendix~\ref{app:wavemodel}.
We selected this snapshot by eye from models with different pitch angles and numbers of arms. It is therefore an illustrative example rather than a quantitative model of the Galaxy.

\begin{figure}
  \centering
  \includegraphics[width=\columnwidth]{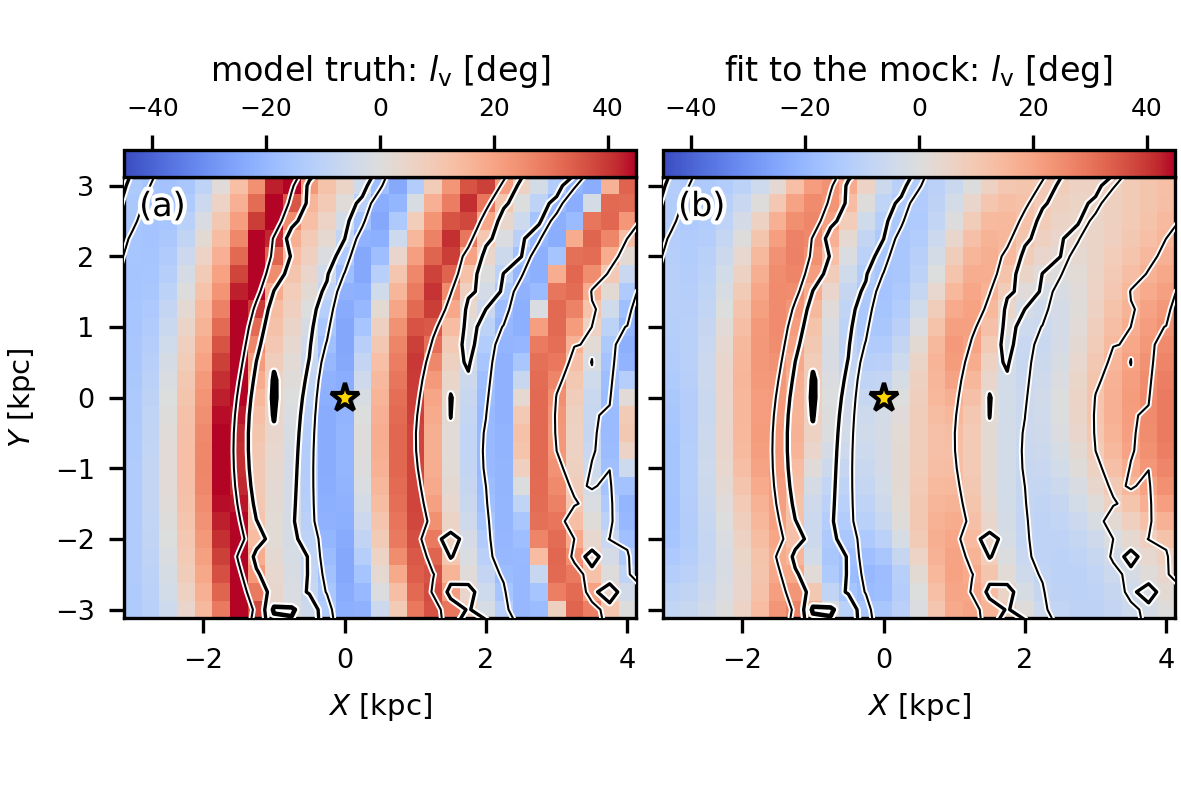}
  \caption{Maps of $\lv$ around the Sun for a test-particle model of a two-armed density wave. The model and mock
  data are described in Appendix~\ref{app:wavemodel}.
  \textit{(a)} True $\lv$ of the model. \textit{(b)} Posterior mean of $\lv$ recovered from the mock data.
Contours show the surface-density contrast, $\Sigma/\langle\Sigma\rangle-1$, at the 60th, 80th, and 92nd percentiles, with thicker lines indicating higher levels. Here, $\langle\Sigma\rangle$ is the mean surface density at the same Galactocentric radius within the area shown. The star marks the Sun.}
  \label{fig:wavemaps}
\end{figure}

\begin{figure}
  \centering
  \includegraphics[width=\columnwidth]{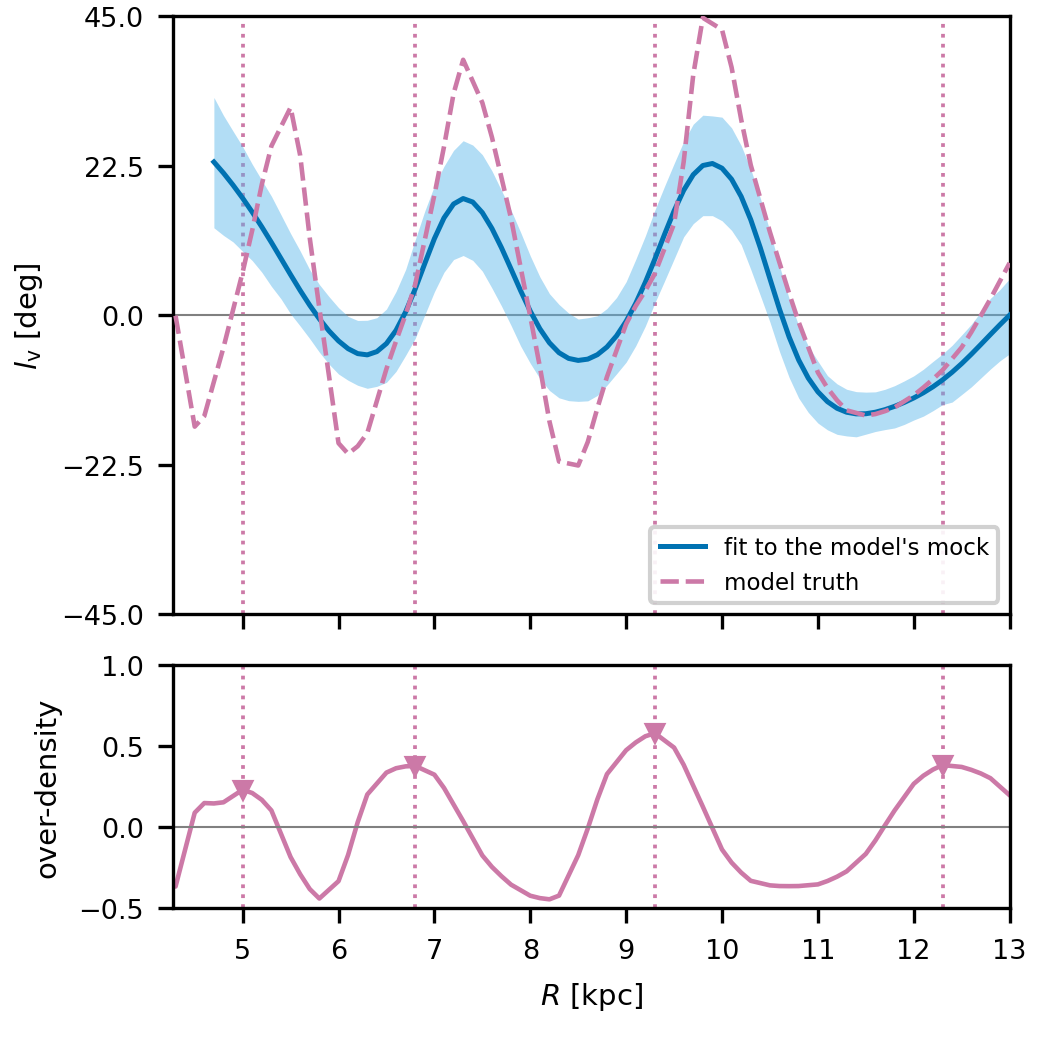}
  \caption{Radial profiles of the test-particle model with a two-armed density wave along $\phi = 0^\circ$ in Fig.~\ref{fig:wavemaps}
  \textit{Top:} Vertex deviation $\lv$. The dashed pink line shows the true $\lv$ of the model. The blue line and the
  shaded region show the posterior mean and the 68 per cent band recovered from the mock data.
  \textit{Bottom:} Over-density of the model, defined as the surface-density contrast, $\Sigma / \langle \Sigma \rangle - 1$ in
  Fig.~\ref{fig:wavemaps}. Triangles mark its maxima, whose radii are shown by the dotted vertical lines in both panels.}
  \label{fig:wavemodel}
\end{figure}

Fig.~\ref{fig:wavemaps} compares the true model of $\lv$ with that recovered from the mock data, while Fig.~\ref{fig:wavemodel} shows the corresponding $\lv$ profiles as a function of radius along a line of constant azimuth. The mock data were generated following \citet{funakoshi2026}, using the spatial sampling and observational uncertainties of the observed data; details are given in Appendix~\ref{app:wavemodel}. In the true model map, $\lv$ changes from negative to positive near each density maximum and from positive to negative around the successive minima. The recovered map preserves these sign changes, although with a reduced amplitude, due to the limited number of sample and the added uncertainties to the mock data. This test shows that our method can resolve variations in $\lv$ with a wavelength of ${\sim}2.5$~kpc under the sampling and observational uncertainties of our data.

The observed change of $\lv$ from negative to positive around the spiral arm density maxima implies that the arms are located inside the CR, as shown in \citet{Roca-Fabrega2014}. Note that our sign convention for $\lv$ is opposite to that of \citet{Roca-Fabrega2014}. If the observed pattern is such a density wave, OD-4, which is the farthest density enhancement showing this $\lv$ change, should therefore
lie inside CR of the pattern. 
If we take the radius of OD-4, $R\approx9.4$~kpc, as a lower limit on $R_{\mathrm{CR}}$, we can place an upper limit on the pattern speed. For a flat rotation curve,
\begin{equation}
\Omega_{\mathrm{p}} = \frac{V_{\mathrm{c}}}{R_{\mathrm{CR}}}
< \frac{V_{\mathrm{c}}}{9.4~\mathrm{kpc}} .
\label{eq:omegap}
\end{equation}
With $V_{\mathrm{c}}=239$~km~s$^{-1}$, obtained by subtracting the solar peculiar motion of 12.24~km~s$^{-1}$ \citep{Schonrich2010} from its Galactocentric azimuthal velocity (Section~\ref{sec:coordinates}), this gives $\Omega_{\mathrm{p}}<26$~km~s$^{-1}$~kpc$^{-1}$, assuming a rigidly rotating
trailing spiral, a CR beyond $R=9.4$~kpc, and a flat rotation curve.

Our upper limit on the pattern speed can also be compared with estimates for the Galactic bar. Values of $\Omega_{\mathrm{bar}}\simeq33$--$41$~km~s$^{-1}$~kpc$^{-1}$ have been obtained in several studies \citep[e.g.][]{portail2017,sanders2019,bovy2019,clarke2022}, while still higher values of $53$--$56$~km~s$^{-1}$~kpc$^{-1}$ have also been proposed \citep[e.g.][]{dehnen2000,antoja2014}. These values are above our upper limit of $\Omega_{\mathrm{p}}<26$~km~s$^{-1}$~kpc$^{-1}$. However, \citet{horta2025} recently obtained a substantially lower bar pattern speed of $\Omega_{\mathrm{bar}}=24\pm3$~km~s$^{-1}$~kpc$^{-1}$. 
If this is true, the spiral arm pattern speed could be similar to the bar.

\subsection{Dynamic spiral arms}\label{sec:dynamiclike}

In the outer part of our map, the relation between $\lv$ and the density differs from that expected for a
density wave. At the density maxima, $\lv$ does not pass through zero but lies at its extrema:
it is positive at the maxima of OD-10 and OD-9, which are located near the Perseus arm of \citet{reid2019}, and negative at the maximum of OD-16, which follows their Outer arm, although it is less negative at $\phi=-5^\circ$.
Hence, the spiral arms in the outer part of our map may be closer to dynamic arms than to a density wave.
If so, the positive $\lv$ around OD-10 and OD-9 and the negative $\lv$ around OD-16 would correspond
to a disrupting and a growing phase, respectively, as seen in the simulation of \citet{funakoshi2024}.

\subsection{Coexistence of the two types of behaviour}\label{sec:coexistence}

Our results suggest density-wave-like behaviour at $R\approx7$--9.5~kpc and dynamic-arm-like behaviour at $R\gtrsim10$~kpc. Cosmological simulations also show that spiral structure within a single galaxy need not be described by a single mechanism. \citet{grand2026} found different types of spiral structure coexisting within the same disc at a given time, as well as changes in spiral-arm behaviour over time. While these structures cannot be directly identified with those inferred here from $\lv$, their results illustrate that multiple types of spiral structure can occur within the same galaxy. One possible explanation for such complex behaviour is the superposition of multiple spiral modes with different pattern speeds. 
The pattern behaves
like a density wave where a single mode dominates, whereas where the modes
overlap in radius, their interference makes the arms appear to grow and
disrupt like dynamic arm \citep{Sellwood2014}.

A caveat to this study is that we did not model the effect of the Galactic bar on the velocity ellipse. The outer Lindblad resonance of the bar may overlap with the region where we found the changes in the sign of $\lv$. Since the bar itself can change the orientation of the velocity ellipse near its resonances \citep[e.g.][]{dehnen2000}, part of the observed pattern may therefore be caused by the bar rather than by the spiral arms.

\citet{Khanna2026} mapped $l_\mathrm{v}$ of young giants with \Gaia DR3
using independent $1\times1$\,kpc bins.\footnote{Their sign convention for
$l_\mathrm{v}$ is opposite to ours; we reversed their sign for this
comparison.} Their map shows a quadrupole-like pattern around the Sun,
with positive $l_\mathrm{v}$ in the first and third Galactic quadrants and
negative $l_\mathrm{v}$ in the second and fourth, which is not seen in our
map. Otherwise, the two maps are broadly consistent. This discrepancy,
which may arise from differences in data, sample selection or modelling,
deserves further investigation.

\section{Summary}\label{sec:summary}

In this study, we mapped the vertex deviation $\lv$ of 12\,899 young giants in the Galactic disc using
\textit{Gaia} DR4, and compared it with the density distribution of young giants and with the spiral arms traced by
HMSFRs. We inferred the velocity field with a hierarchical Bayesian forward model that accounts for measurement errors. This provides a spatially resolved map of $\lv$ and its uncertainty.

Our main result is that the kinematic behaviour of the arm varies with Galactocentric radius. This suggests that density-wave-like and dynamic-arm-like behaviour coexist in the Milky Way disc.
\begin{enumerate}
\item In the outer disc ($R \gtrsim 10$~kpc), $\lv$ does not show the density-wave-like pattern of sign changes. At many peaks in the young-giant density distribution, $\lv$ takes positive or negative values. This behaviour can be consistent with that seen in simulations of dynamic spiral arms. Comparison with the arm loci of \citet{reid2019} shows predominantly positive $\lv$ near the Perseus arm and negative $\lv$ near the Outer arm, in agreement with the results for classical Cepheids reported by \citet{funakoshi2024}.
\item In the inner disc ($R\approx7$--9.5~kpc), $\lv$ appears to change sign both near density maxima and in inter-arm regions, with a radial wavelength comparable to the separation between arms, as expected for nearly rigidly rotating density-wave patterns.
If the inner-disc behaviour is produced by a rigidly rotating density wave, the observed pattern of sign changes in $\lv$ matches that expected inside corotation. This interpretation constrains the pattern speed to $\Omega_{\mathrm{p}}<26$~km~s$^{-1}$~kpc$^{-1}$.
\end{enumerate}
Our results therefore suggest that two types of spiral behaviour coexist in the Milky Way disc. Cosmological simulations also show that spiral structure within a single galaxy need not be described by a single mechanism \citep{grand2026}. One possible explanation for such complex behaviour is the superposition of multiple spiral modes with different pattern speeds. 
The pattern behaves
like a density wave where a single mode dominates, whereas where the modes
overlap in radius, their interference makes the arms appear to grow and
disrupt like dynamic arm \citep{Sellwood2014}. 
Where the modes are well separated in radius, they behave like density
waves, whereas where they overlap, the arms appear to grow and disrupt like dynamic arms
\citep{Sellwood2014,Kumamoto16}. Thus, the coexistence of different spiral behaviours does not necessarily require distinct spiral-arm mechanisms operating independently.

Future work should include the effect of the Galactic bar and investigate the patterns of $\lv$ produced by produced by other types of spiral arms, such as
tidally induced kinematic spiral arms and manifold-driven spiral arms.
Comparing tracers of different ages would also help reveal how the relation between $\lv$ and spiral structure depends on stellar age.

\section*{Acknowledgements}
NF thanks Santi Roca-Fàbrega for useful comments and suggestions.
NF and DK acknowledged support from MWGaiaDN, a Horizon Europe Marie Sk\l{}odowska-Curie Actions Doctoral Network funded under grant agreement no. 101072454 and also funded by UK Research and Innovation (EP/X031756/1). This work was also partly supported by the UK's Science \& Technology Facilities Council (STFC grant ST/S000216/1, ST/W001136/1). BT and NF acknowledge financial support from the Wenner-Gren Foundation (grant Nos.\ \mbox{FT2025-0009} and \mbox{WUP2026-0005}).
BT and NF acknowledge support from the Royal Physiographic Society in Lund through Stiftelsen Walter Gyllenbergs. BT also acknowledges support from the Society through the M\"{a}rta och Erik Holmbergs donations. ASA acknowledges the funding body, the UAE Ministry of Presidential Affairs, for their support.
RJJG is supported by an STFC Ernest Rutherford Fellowship (ST/W003643/1). JASH is supported by UKRI Ernest Rutherford Fellowship ST/Z510245/1.

This work has made use of data from the European Space Agency (ESA) mission \Gaia  (\url{https://www.cosmos.esa.int/gaia}), processed by the \Gaia Data Processing and Analysis Consortium (DPAC, \url{https://www.cosmos.esa.int/web/gaia/dpac/consortium}). Funding for the DPAC has been provided by national institutions, in particular the institutions participating in the \Gaia Multilateral Agreement. 

The authors used Claude anthropic to assist with the analysis code and drafting and revising parts of the manuscript. The authors checked all results and takes full responsibility for the content.

The authors declare no conflicts of interest.

\section*{Data Availability}
The observational data used in this work are all publicly available. The test-particle simulation data underlying this article will be shared on reasonable request to the corresponding author.



\bibliographystyle{mnras}
\bibliography{example} 




\appendix

\section{Priors and reference model}\label{app:reference}

This appendix describes how the prior on the fields (Section~\ref{sec:fields}) was implemented.
Table~\ref{tab:priors} lists the parameters of the model and their priors.

We wrote the spline coefficients of field $j$ in equation~(\ref{eq:spline}) as follows:
\begin{equation}
  c_{jm} = F^{(0)}_j(R_m) + u_j\, t_{jm} ,
  \label{eq:coef}
\end{equation}
where $R_m$ is the Galactocentric radius of knot $m$, $F^{(0)}_j$ is the reference model, and $t_{jm}$ are the scaled
coefficients. For the fields $g$ and $g_{\mathrm{w}}$ of equation~(\ref{eq:fraction}), the reference model is zero and $u_j = 1$. The reference model was determined by a maximum-likelihood fit to the \textit{Gaia} DR3 velocities of the
young giants of \citet{poggio2026}, and its coefficients are listed in Table~\ref{tab:reference}.

We applied the penalty of equation~(\ref{eq:prior}) in the following discrete form. For the vector $\boldsymbol{t}_j$
of the scaled coefficients of field $j$, the prior is Gaussian,
\begin{equation}
  p(\boldsymbol{t}_j \mid \tilde{\rho}_j) = \mathcal{N}\!\left(\boldsymbol{t}_j;\, \boldsymbol{0},\, \mathsf{Q}_j^{-1}\right) , \qquad
  \mathsf{Q}_j = \frac{\mathsf{P}}{\rho_j^2} + \frac{\mathsf{I}}{\tau^2} ,
  \label{eq:prior_discrete}
\end{equation}
where $\mathsf{Q}_j$ is the precision matrix, $\mathsf{I}$ is the identity matrix, and the matrix $\mathsf{P}$ is defined by
\begin{equation}
  \boldsymbol{t}^{\mathsf{T}} \mathsf{P}\, \boldsymbol{t} =
  \sum_{a,b} \left[ \left(\delta_X^2 t\right)_{ab}^2 + \left(\delta_Y^2 t\right)_{ab}^2
  + 2 \left(\delta_X \delta_Y t\right)_{ab}^2 \right] .
  \label{eq:penalty}
\end{equation}
Here, $t_{ab}$ is the scaled coefficient $t_{jm}$ of a given field at the knot $m$ with grid indices $(a, b)$
in $X$ and $Y$,
$(\delta_X^2 t)_{ab} = t_{a+1,b} - 2 t_{ab} + t_{a-1,b}$,
$(\delta_Y^2 t)_{ab} = t_{a,b+1} - 2 t_{ab} + t_{a,b-1}$, and
$(\delta_X \delta_Y t)_{ab} = t_{a+1,b+1} - t_{a+1,b} - t_{a,b+1} + t_{ab}$. Each sum runs over the knots for which the
difference is defined. We set $\rho_j = \tilde{\rho}_j\, h / (1~\mathrm{kpc})$, so that the first term of $\mathsf{Q}_j$ approximates
the integral in equation~(\ref{eq:prior}). The second term is the weak penalty on the coefficient values
that makes the prior proper, for which we set $\tau = 60$.

\begin{table}
  \centering
    \caption{Parameters of the model and their priors. For the fields, $u_j$ is the fixed constant of
  equation~(\ref{eq:prior}), and $\tilde{\rho}$ is the strength of the prior (equation~\ref{eq:hyper}).
  The last column gives the posterior median of $\tilde{\rho}$ for the fields and of the parameter itself
for the other rows.}
  \label{tab:priors}
  \begin{tabular}{@{}llll@{}}
    \toprule
    Parameter & $u_j$ & Prior & Posterior median \\
    \midrule
    \multicolumn{4}{@{}l}{\textit{Fields of the cold component}} \\
    $\mu_R$     & 10~km~s$^{-1}$ & $\ln \tilde{\rho} \sim \mathcal{U}(\ln 0.05, \ln 50)$ & 1.46 \\
    $\mu_\phi$  & 10~km~s$^{-1}$ & same & 1.61 \\
    $\mu_z$     & 10~km~s$^{-1}$ & same & 0.43 \\
    $s_R$       & 0.3            & same & 1.83 \\
    $\kappa$    & 5~km~s$^{-1}$  & same & 4.96 \\
    $s_\phi$    & 0.3            & same & 4.21 \\
    $s_z$       & 0.3            & same & 1.63 \\
    \midrule
    \multicolumn{4}{@{}l}{\textit{Warm population}} \\
    $g_{\mathrm{w}}$ (field) & 1 & $\tilde{\rho} = 1$, fixed & -- \\
    $c_{\mathrm{w}}$ & --        & $\operatorname{logit}^{-1}(c_{\mathrm{w}}) \sim \mathrm{Beta}(2, 6)$ & 0.18$^{a}$ \\
    $\delta_{\mathrm{w}}$ & --   & $\mathcal{N}(0, 20^2)$ & $-2.2$~km~s$^{-1}$ \\
    $\sigma_{\mathrm{w},R}$    & -- & $\ln(\sigma_{\mathrm{w},R} ) \sim \mathcal{N}(\ln 30, 0.5^2)$ & 32~km~s$^{-1}$ \\
    $\sigma_{\mathrm{w},\phi}$ & -- & same & 26~km~s$^{-1}$ \\
    $\sigma_{\mathrm{w},z}$    & -- & $\ln(\sigma_{\mathrm{w},z}) \sim \mathcal{N}(\ln 15, 0.5^2)$ & 18~km~s$^{-1}$ \\
    \midrule
    \multicolumn{4}{@{}l}{\textit{Hot population}} \\
    $g$ (field) & 1              & $\tilde{\rho} = 1$, fixed & -- \\
    $c_0$       & --             & $\operatorname{logit}^{-1}(c_0) \sim \mathrm{Beta}(1, 20)$ & 0.08$^{a}$ \\
    $v_{\mathrm{h}}$ & --        & $\mathcal{N}(200, 100^2)$& 202~km~s$^{-1}$ \\
    $\sigma_{\mathrm{h},R}$    & -- & $\ln(\sigma_{\mathrm{h},R}) \sim \mathcal{N}(\ln 100, 1)$ & 129~km~s$^{-1}$ \\
    $\sigma_{\mathrm{h},\phi}$ & -- & same & 99~km~s$^{-1}$ \\
    $\sigma_{\mathrm{h},z}$    & -- & same & 72~km~s$^{-1}$ \\
    \bottomrule
  \end{tabular}
  \par\smallskip
  {\footnotesize $^{a}$ Value of $\operatorname{logit}^{-1}(c_{\mathrm{w}})$ or $\operatorname{logit}^{-1}(c_0)$,
where $\operatorname{logit}^{-1}(c) = 1/(1 + \mathrm{e}^{-c})$, i.e. the fraction where the field
$g_{\mathrm{w}}$ or $g$ is zero.}
\end{table}

\begin{table}
\centering
\caption{Coefficients of the reference model of the field prior. Each quantity is
a quadratic function of the Galactocentric radius, $a_0 + a_1 x + a_2 x^2$, where
$x = (R - R_{\rm ref})/{\rm kpc}$ and $R_{\rm ref} = 11.0933$~kpc. The first row gives
the mean azimuthal velocity in km\,s$^{-1}$, and the other rows give the natural
logarithms of the three velocity dispersions in km\,s$^{-1}$. These four quantities
correspond to the fields $\mu_\phi$, $s_R$, $s_\phi$, and $s_z$, since $\kappa = 0$ in
the reference model. The mean velocities
$\mu_R$ and $\mu_z$ and the off-diagonal term $\kappa$ are zero in the reference
model. When the model is evaluated, $R$ is limited to the range 4--18~kpc.}
\label{tab:reference}
\begin{tabular}{lrrr}
\toprule
Quantity & $a_0$ & $a_1$ & $a_2$ \\
\midrule
$\langle V_\phi \rangle$ & $233.0015$ & $-1.25085$ & $-0.065301$ \\
$\ln(\sigma_R / {\rm km\,s^{-1}})$ & $2.9075$ & $-0.00730$ & $0.002007$ \\
$\ln(\sigma_\phi / {\rm km\,s^{-1}})$ & $2.5412$ & $-0.06064$ & $0.004010$ \\
$\ln(\sigma_z / {\rm km\,s^{-1}})$ & $2.3663$ & $0.00997$ & $0.008434$ \\
\bottomrule
\end{tabular}
\end{table}

\section{Test-particle model of a density wave}
\label{app:wavemodel}

This appendix describes the test-particle model used in Section~\ref{sec:dwlike} and the mock data generated from it.
The model is a calculation in a fixed potential and follows the method of \citet{dehnen2000}. We used \textsc{agama}
\citep{vasiliev2019} for the orbit integration.

The potential is the sum of an axisymmetric part and a spiral part. The axisymmetric part is a logarithmic potential
with a flat rotation curve, $\Phi_0(R) = V_{\rm c}^2 \ln R$, where $V_{\rm c} = 239.26$~km~s$^{-1}$. The spiral part is
an $m$-armed logarithmic spiral that rotates rigidly with the pattern speed $\Omega_{\rm p}$, and takes the following
form:
\begin{equation}
\Phi_{\rm s}(R, \phi, t) = -A\,T(R)\,
\cos\left[ m\,(\phi - \Omega_{\rm p} t) + \frac{m}{\tan p}\,\ln\frac{R}{R_{\rm s}} \right],
\label{eq:spiralpot}
\end{equation}
where $t$ is time, $p$ is the pitch angle, $R_{\rm s}$ sets the radial position of the arms, and
$T(R) = [1 + (r_1/R)^8]^{-1}\,[1 + (R/r_2)^8]^{-1}$ with $r_1 = 3.5$~kpc and $r_2 = 25$~kpc switches the spiral off at
small and large radii. The arms are trailing. The amplitude is $A = f_{\rm s}\,V_{\rm c}^2 \tan p / m$, so that the maximum
radial force of the spiral is a fraction $f_{\rm s}$ of the axisymmetric force in the tight-winding approximation.

We assumed that the stars were born 150~Myr ago with the distribution function of \citet{dehnen1999} for the
axisymmetric potential, with an exponential surface density of scale length 2.6~kpc and a radial velocity dispersion of
18~km~s$^{-1}$ at all radii. The spiral has its full strength during the whole 150~Myr. For a given present-day
position and velocity, we integrated the orbit backwards in time by 150~Myr in the potential including the spiral, and
evaluated the distribution function at birth with the energy and angular momentum reached there. This gives the
present-day distribution function without noise from a finite number of particles. At each position, we evaluated it on
a grid in $(V_R, V_\phi)$, and computed the surface density, the mean velocity and the
velocity dispersion tensor from sums over the grid. $\lv$ of the model was then computed from this tensor in the same
way as for the data.

Table~\ref{tab:wavemodel} lists the parameters of the model. The radial
spacing of the arms is $\Delta \ln R = 2\pi \tan p / m = 0.33$, which is the same as that of a four-armed spiral with a
pitch angle of about $12^\circ$.

The mock data were generated for the stars of the observed sample, keeping their positions on the sky and their
uncertainties. For each star, we drew a true distance
from the distribution implied by its observed parallax and parallax uncertainty, assuming a uniform prior between 0.02 and 15~kpc. We then drew
$V_R$ and $V_\phi$ from the velocity distribution of the model at that position, and $V_z$ from a Gaussian
distribution with the vertical velocity dispersion of the reference model (Appendix~\ref{app:reference}). Finally, we
computed the parallax, proper motion and line-of-sight velocity, and added Gaussian noise with the covariance matrix of each
star. The noise was redrawn until the mock parallax satisfied the signal-to-noise cut of the sample
(Section~\ref{sec:data}). The mock data contain neither warm nor hot stars, and we fitted them with the cold
component only, i.e. with $f = w = 0$ in equation~(\ref{eq:mixture}).

\begin{table}
\centering
\caption{Parameters of the test-particle model of a density wave.}
\label{tab:wavemodel}
\begin{tabular}{ll}
\hline
Parameter & Value \\
\hline
Number of arms, $m$ & 2 \\
Pitch angle, $p$ & $6^\circ$ \\
Pattern speed, $\Omega_{\rm p}$ & 15~km~s$^{-1}$~kpc$^{-1}$ \\
Reference radius, $R_{\rm s}$ & 8.99~kpc \\
Force ratio, $f_{\rm s}$ & 0.1 \\
Circular velocity, $V_{\rm c}$ & 239.26~km~s$^{-1}$ \\
Scale length of the surface density & 2.6~kpc \\
Radial velocity dispersion at birth & 18~km~s$^{-1}$ \\
\hline
\end{tabular}
\end{table}



\bsp	
\label{lastpage}
\end{document}